\documentclass[aps,prd,reprint,floatfix,amsmath,amssymb,nofootinbib,preprintnumbers]{revtex4-2}
\usepackage{bm,graphicx}
\usepackage{amsmath,amssymb}
\usepackage{mathtools}
\usepackage{physics}
\usepackage[hidelinks]{hyperref}
\hypersetup{pdfauthor={Rin Takada},pdftitle={First-Order Phase Transition to Perturbative Confinement Induced by Fundamental Quarks in Reflection-Twisted Two-Color QCD}}
\graphicspath{{fig/}}
\newcommand{\prlsec}[1]{\textit{#1}.---\ignorespaces}
\newcommand{\diag}{\operatorname{diag}}

\newcommand{\dmod}{\mathrm{mod}\;}
\begin{document}
\preprint{RESCEU-43/26}
\title{First-Order Phase Transition to Perturbative Confinement\texorpdfstring{\\}{ }Induced by Fundamental Quarks in Reflection-Twisted Two-Color QCD}
\author{Rin Takada}
\email{Contact author: takada-rin@resceu.s.u-tokyo.ac.jp}
\affiliation{Research Center for the Early Universe (RESCEU), Graduate School of Science, The University of Tokyo, 7-3-1 Hongo, Bunkyo, Tokyo 113-0033, Japan}
\begin{abstract}
We insert a spatial reflection into the partition function of hot two-color QCD.
In conventional QCD, dynamical fundamental quarks break center symmetry, and the Polyakov loop is no longer an exact order parameter.
Here, by contrast, the Polyakov loop on the reflection plane is an exact order parameter, even for a single flavor of any mass.
The corresponding symmetry is not center symmetry but a $\mathbb Z_2$ symmetry that combines a center transformation with a second spatial reflection.
Without quarks, the confined and deconfined phases on the plane are degenerate at one loop, and the quarks lift this degeneracy.
The phase of the reflection acting on the quarks corresponds to an imaginary quark chemical potential.
As it increases, the Roberge-Weiss transition between two deconfined phases occurs away from the plane.
On the plane, the same transition is a first-order transition from deconfinement to perturbative confinement.
\end{abstract}
\maketitle

\prlsec{Introduction}
In pure Yang-Mills theory, the expectation value of the fundamental Polyakov loop is an order parameter of center symmetry: it vanishes in the confined phase and is nonzero in the deconfined phase~\cite{Polyakov,Susskind,tHooft,SY}.
In quantum chromodynamics (QCD), dynamical quarks in the fundamental representation break center symmetry explicitly~\cite{GreenKarsch,Holland}.
Physically, they screen a static quark: in the hadronic phase at low temperature, the static quark combines with a dynamical antiquark to form a color-singlet meson~\cite{Bali,Megias}.
Since this meson has a finite energy, the static quark has a finite free energy.
Interestingly, a nonzero Polyakov loop expectation value, which signals deconfinement in pure Yang-Mills theory, thus arises in the hadronic phase precisely because the static quark is confined in a hadron~\cite{Bazavov}.
The Polyakov loop expectation value is nonzero in both phases, so it no longer distinguishes them.

With flavor-dependent phases in the boundary conditions of the quarks, however, a center transformation combined with a cyclic permutation of the flavors is a symmetry, and the Polyakov loop is an order parameter of this color-flavor center symmetry even in the presence of fundamental quarks~\cite{Kouno,Iritani,Cherman,Furusawa}.
These boundary conditions arise in the theory with a flavor symmetry operator inserted into the partition function.
In general, inserting a symmetry operator into the partition function changes the boundary conditions of the fields and can change the phase structure of the theory at high temperature, and such theories have been actively studied~\cite{RW,KYY,UnsalPRL,CFS}.
Boundary conditions with a spatial reflection have also been used in lattice gauge theory~\cite{Mages} and quantum spin chains~\cite{Tu}.

We insert a spatial reflection~\cite{YM}.
In pure Yang-Mills theory, the fundamental Polyakov loop on the reflection plane is then an order parameter of center symmetry, and for two colors the confined and deconfined phases on the plane are degenerate at one loop~\cite{YM}.
In this Letter, we add dynamical fundamental quarks to this theory and find that even a single flavor induces a first-order transition to confinement on the reflection plane.
The reflection operator for the quark field has a $U(1)$ phase, which corresponds to an imaginary quark chemical potential~\cite{RW,dFP,DEL}.
Although the quarks break center symmetry explicitly, an exact $\mathbb Z_2$ symmetry exists for any $U(1)$ phase, any quark masses, and any number of flavors, even one.
This symmetry combines a center transformation with a second spatial reflection.
Because the two reflections anticommute on spinors, the second reflection plays the role of the flavor permutation in color-flavor center symmetry.
The symmetry therefore requires neither several flavors of equal mass nor a specific relation among their phases.
Its order parameter is the expectation value of the fundamental Polyakov loop on the reflection plane.

At high temperature, where asymptotic freedom~\cite{GW,Politzer} makes the coupling small~\cite{CollinsPerry}, the quarks alone lift the degeneracy at one loop.
When the $U(1)$ phase vanishes, they select the deconfined phase.
As the phase increases, the Roberge-Weiss transition~\cite{RW} between two deconfined phases occurs away from the reflection plane.
On the plane, the same transition restores the $\mathbb Z_2$ symmetry and takes the deconfined phase to the confined phase.
At one loop, the location of the transition point does not depend on the quark masses, the number of flavors, or the temperature.

Confinement realized at weak coupling is called perturbative confinement~\cite{FS}.
In the known mechanisms, the confined phase is realized by adjoint fermions with periodic boundary conditions~\cite{Hosotani,Meisinger,KYY,UnsalPRL,Myers,Cossu,DunneUnsal}, by a double-trace deformation of the action~\cite{UnsalYaffe,ShifmanUnsal}, by adjoint fermions combined with quarks under flavor-dependent boundary conditions~\cite{KanazawaUnsal,Unsal}, or by the gluons themselves.
The last occurs at one loop under an imaginary angular velocity~\cite{CFS,CFS2,ZXH} or an imaginary acceleration~\cite{ChenAccel}, and at two loops under a spatial reflection~\cite{YM}.
Here the two phases are degenerate at one loop without quarks.
Even a single flavor of fundamental quarks of any finite mass can therefore select the confined phase already at one loop.
This is a new mechanism of perturbative confinement.

\prlsec{Reflection-twisted pure Yang-Mills theory}
We consider reflection-twisted pure $SU(2)$ Yang-Mills theory~\cite{YM} at temperature $T=1/\beta$.
Let $\hat R_z$ be the unitary operator that implements the spatial reflection $R_z\colon(x,y,z)\mapsto(x,y,-z)$.
We insert it into the partition function:
\begin{equation}
 Z_R=\Tr_{\rm phys}\bigl(\hat R_z\mathrm e^{-\beta\hat H_{\rm YM}}\bigr),\qquad
 F_R=-T\ln Z_R.
 \label{eq:ZR}
\end{equation}
Here $\Tr_{\rm phys}$ is the trace over the physical states, which satisfy Gauss's law.
An operator inserted into the trace appears in the path integral as a boundary condition on the fields~\cite{Dunne}.
The gluon field then satisfies
\begin{equation}
 A_\mu(\tau+\beta,R_z\bm x)
  ={(R_z)_\mu}^{\nu} A_\nu(\tau,\bm x),
 \label{eq:gauge}
\end{equation}
where the matrix ${(R_z)_\mu}^{\nu}=\diag(1,1,1,-1)$ acts on the vector index.
Applying Eq.~\eqref{eq:gauge} twice shows that the gluon field has period $2\beta$.
We call the spacetime with this period the double cover and denote its temperature by $T'=T/2$.

\begin{figure}[t]
 \centering
 \includegraphics[width=\columnwidth]{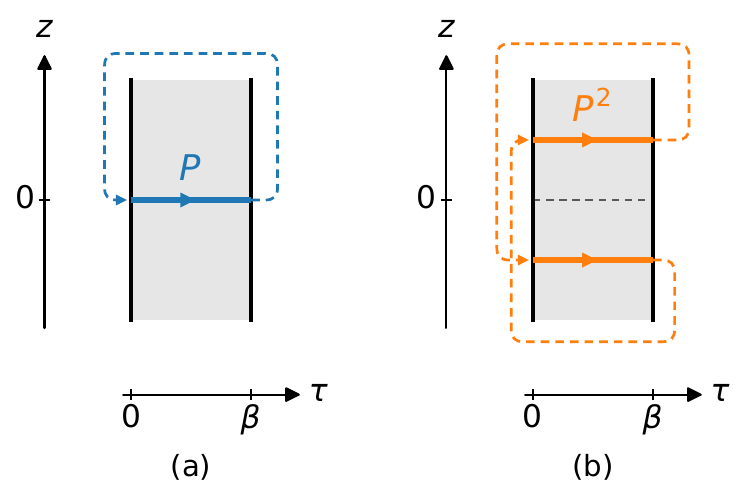}
 \caption{Wilson lines in the imaginary-time direction for a uniform background, taken from Ref.~\cite{YM}. (a) A line on the reflection plane returns to its starting point after $\beta$ and gives the Polyakov loop $P$. (b) A line away from the plane closes only after $2\beta$ and gives $P^2$.}
 \label{fig:geometry}
\end{figure}

On the reflection plane $z=0$, a Wilson line in the imaginary-time direction closes after $\beta$ and gives the Polyakov loop $P$, as in Fig.~\ref{fig:geometry}(a).
Away from the plane, it reaches the mirror point after $\beta$ and closes after $2\beta$, as in Fig.~\ref{fig:geometry}(b).
A center transformation is a gauge transformation $\Omega$ with $\Omega(\tau+\beta,R_z\bm x)=-\Omega(\tau,\bm x)$.
It preserves Eq.~\eqref{eq:gauge} and maps $P$ to $-P$, so the expectation value of the fundamental Polyakov loop $L=\tfrac12\tr P$ on the reflection plane is an order parameter of center symmetry.
The Wilson line that closes after $2\beta$, by contrast, is invariant.

For the uniform background $\bar A_\tau=\phi\sigma^3/(2g\beta)$ with vanishing spatial components, $P=\diag(\mathrm e^{\mathrm i\phi/2},\mathrm e^{-\mathrm i\phi/2})$, so that $L=\cos(\phi/2)$. The Polyakov loop away from the reflection plane is $P^2$.
The background $P_{\rm c}=\diag(\mathrm i,-\mathrm i)$ at $\phi=\pi$ corresponds to the confined phase, $L=0$, and $\pm P_{\rm d}=\pm\bm1$ at $\phi=0,2\pi$ to the deconfined phase, $L=\pm1$.

With the conventional boundary condition, the one-loop Polyakov loop potential is the GPY-W potential~\cite{GPY,Weiss},
\begin{equation}
 V_{\text{GPY-W}}(T,P)=\frac{4\pi^2T^4}{3}
  \biggl[B_4\biggl(\biggl(\frac{\phi}{2\pi}\biggr)_{\dmod1}\biggr)-\frac1{60}\biggr],
 \label{eq:gpy}
\end{equation}
where $B_4(x)=x^2(1-x)^2-\tfrac1{30}$ is the fourth Bernoulli polynomial and $(x)_{\dmod1}$ is the fractional part of $x$.

In the reflection-twisted theory, the one-loop Polyakov loop potential is the GPY-W potential of the conventional theory at temperature $T'$, with the Polyakov loop replaced by $P^2$~\cite{YM}:
\begin{align}
V_{\rm g}^{(1)}&=V_{\text{GPY-W}}(T',P^2)\notag\\
 &=\frac{\pi^2T^4}{12}\biggl[B_4\biggl(\biggl(\frac{\phi}{\pi}\biggr)_{\dmod1}\biggr)-\frac1{60}\biggr].
 \label{eq:cover}
\end{align}
Equation~\eqref{eq:cover} depends on $P$ only through $P^2$, the Polyakov loop away from the reflection plane.
Its global minima are the two center elements, $P^2=\pm\bm1$.
On the reflection plane, $P^2=\bm1$ corresponds to the deconfining backgrounds $\pm P_{\rm d}$ with $L=\pm1$, and $P^2=-\bm1$ to the confining background $P_{\rm c}$ with $L=0$.
The confined and deconfined phases are therefore degenerate at one loop~\cite{YM}.

Center symmetry protects only the degeneracy of $P_{\rm d}$ and $-P_{\rm d}$.
The degeneracy with $P_{\rm c}$ is not protected by any symmetry.

\prlsec{Contribution of dynamical fundamental quarks}
The Polyakov loop of the double cover, $P^2$, acts on the gluon fluctuation as $a_\mu\mapsto P^{-2}a_\mu P^2$, and the center elements $P^2=\pm\bm1$ act trivially on this adjoint representation.
This is why the deconfining backgrounds $\pm P_{\rm d}$ ($P_{\rm d}^2=\bm1$) and the confining background $P_{\rm c}$ ($P_{\rm c}^2=-\bm1$) are degenerate.
On a quark field in the fundamental representation, $P^2$ acts as $\psi\mapsto P^{-2}\psi$, so quarks distinguish $P^2=\bm1$ from $P^2=-\bm1$ by a sign.
To see which background they select, we add $N_f$ flavors of Dirac quarks, as in two-color QCD~\cite{Kogut}, to the reflection-twisted theory.

Under the reflection, the quark field transforms as $\psi(\tau,\bm x)\mapsto\mathrm e^{-\mathrm i\theta}\gamma_z\gamma_5\psi(\tau,R_z\bm x)$, which leaves the action invariant.
The phase $\theta$ originates from the invariance of the action under the $U(1)$ transformation $\psi\mapsto\mathrm e^{-\mathrm i\theta}\psi$.
Let $\hat R_\theta$ be the unitary operator that implements this reflection of the quark field together with that of the gluon field, and define the partition function of reflection-twisted two-color QCD as
\begin{equation}
 Z_R(\theta)=\Tr_{\rm phys}\bigl(\hat R_\theta\mathrm e^{-\beta\hat H}\bigr).
 \label{eq:ZRtheta}
\end{equation}
The $U(1)$ transformation is generated by the net quark number $\hat Q$, so $\hat R_\theta=\hat R_0\mathrm e^{\mathrm i\theta\hat Q}$.
Since $\hat Q$ commutes with $\hat H$,
\begin{equation}
 Z_R(\theta)=\Tr_{\rm phys}\bigl(\hat R_0\mathrm e^{-\beta(\hat H-\mu\hat Q)}\bigr),\qquad
 \mu=\mathrm i\theta T.
 \label{eq:mu}
\end{equation}
The phase $\theta$ therefore corresponds to the imaginary quark chemical potential $\mu=\mathrm i\theta T$~\cite{RW}.
Applying the reflection to the antiperiodic quark field yields the boundary condition
\begin{equation}
 \psi(\tau+\beta,R_z\bm x)
 =-\mathrm e^{-\mathrm i\theta}\gamma_z\gamma_5\psi(\tau,\bm x).
 \label{eq:fermion}
\end{equation}
Applying Eq.~\eqref{eq:fermion} twice gives
\begin{equation}
 \psi(\tau+2\beta,\bm x)=-\mathrm e^{-2\mathrm i\theta}\psi(\tau,\bm x).
 \label{eq:twice}
\end{equation}
This is the boundary condition of the quark field in the conventional theory at temperature $T'$ with the imaginary quark chemical potential $\mathrm i\theta T=2\mathrm i\theta T'$.

\prlsec{Exact symmetry with fundamental quarks}
A center transformation, $\psi\mapsto\Omega\psi$, preserves the action and Eq.~\eqref{eq:gauge}.
Since $\Omega(\tau+\beta,R_z\bm x)=-\Omega(\tau,\bm x)$, however, it reverses the sign of the right-hand side of Eq.~\eqref{eq:fermion}, so dynamical fundamental quarks break center symmetry explicitly.
Combining the center transformation with another reflection nevertheless gives a symmetry.
Let $R_x\colon x\mapsto2x_0-x$ be the reflection about an arbitrary plane $x=x_0$ perpendicular to the reflection plane $z=0$.
Under it, the gluon field transforms as a vector and the quark field as $\psi(\tau,\bm x)\mapsto\gamma_x\gamma_5\psi(\tau,R_x\bm x)$.
The two reflections commute on spacetime but anticommute on spinors, $\{\gamma_x\gamma_5,\gamma_z\gamma_5\}=0$.
This transformation therefore also reverses the sign in Eq.~\eqref{eq:fermion}.
Combined with the center transformation, it then preserves the action and both boundary conditions, Eqs.~\eqref{eq:gauge} and \eqref{eq:fermion}.
The combined transformation applied twice is a conventional gauge transformation, so it generates an exact $\mathbb Z_2$ symmetry for any quark masses, any $\theta$, and any $N_f$.

This symmetry maps the fundamental Polyakov loop on the reflection plane as $L(x,y)\mapsto-L(2x_0-x,y)$.
Since $x_0$ is arbitrary, choosing $x_0=x$ makes $\expval{L}$ an order parameter of the $\mathbb Z_2$ symmetry at every point of the plane.
In conventional QCD, dynamical quarks screen a static quark, and $\expval{L}\neq0$ in the hadronic phase as well as in the deconfined phase.
Here, by contrast, $\expval{L}=0$ in the confined phase, where the symmetry is unbroken, and $\expval{L}\neq0$ only in the deconfined phase, where it is spontaneously broken.

\prlsec{One-loop Polyakov loop potential}
For massless quarks,
the quark contribution to the one-loop free energy is
\begin{equation}
 F_{R,{\rm q}}^{(1)}=-\frac{N_fT}{2}\Tr\ln(-\bar D^2),
 \label{eq:det}
\end{equation}
where $\bar D_\mu$ is the covariant derivative in the background $\bar A_\mu$, acting in the fundamental representation, and the trace runs over quark fields obeying Eq.~\eqref{eq:fermion}, including their spinor and color indices.
We impose the boundary condition by projection~\cite{YM}.
For a function $\varPsi$ obeying Eq.~\eqref{eq:twice}, let $(\mathsf S_{\rm q}\varPsi)(\tau,\bm x)\coloneqq\mathrm e^{\mathrm i\theta}\gamma_z\gamma_5\varPsi(\tau+\beta,R_z\bm x)$.
Equation~\eqref{eq:fermion} then reads $\mathsf S_{\rm q}\varPsi=\varPsi$, and Eq.~\eqref{eq:twice} implies $\mathsf S_{\rm q}^2=1$.
Inserting the projector $\tfrac12(1+\mathsf S_{\rm q})$ into the trace in Eq.~\eqref{eq:det} gives
\begin{align}
 F_{R,{\rm q}}^{(1)}
 &=-\frac{N_fT}{2}\Tr_{2\beta}^{\rm q}\biggl[\frac{1+\mathsf S_{\rm q}}{2}\ln(-\bar D^2)\biggr]\notag\\
 &=-\frac{N_fT'}{2}\Tr_{2\beta}^{\rm q}\ln(-\bar D^2),
 \label{eq:projq}
\end{align}
where $\Tr_{2\beta}^{\rm q}$ is the trace over functions obeying Eq.~\eqref{eq:twice}.
The term with $\mathsf S_{\rm q}$ vanishes because $-\bar D^2$ is proportional to the unit matrix in the spinor indices and $\tr(\gamma_z\gamma_5)=0$.
Equation~\eqref{eq:projq} has the form of Eq.~\eqref{eq:det} with $T$ replaced by $T'$ and the boundary condition~\eqref{eq:fermion} by~\eqref{eq:twice}.
It therefore equals the one-loop free energy of quarks in the conventional theory at temperature $T'$ with the imaginary quark chemical potential $2\mathrm i\theta T'=\mathrm i\theta T$, and its Polyakov loop is again $P^2$.
Performing the Matsubara sum and dropping terms independent of the background, we obtain the total Polyakov loop potential $V_{\rm eff}^{(1)}\coloneqq V_{\rm g}^{(1)}+F_{R,{\rm q}}^{(1)}/V$, with $V$ the spatial volume:
\begin{align}
V_{\rm eff}^{(1)}
 &=V_{\text{GPY-W}}(T',P^2)
   -2N_fT'\int\!\!\frac{\dd^3k}{(2\pi)^3}\;\ln h(\phi)\notag\\
 &=\frac{\pi^2T^4}{12}\biggl[
  B_4\biggl(\biggl(\frac{\phi}{\pi}\biggr)_{\dmod1}\biggr)-\frac1{60}\notag\\
 &\quad-N_f\sum_{\pm}
  B_4\biggl(\biggl(\frac{\phi\pm2\theta+\pi}{2\pi}\biggr)_{\dmod1}\biggr)\biggr],
 \label{eq:total}
\end{align}
with $r=\mathrm e^{-k/T'}$, $k=\norm{\bm k}$, and
\begin{equation}
 h(\phi)=\prod_\pm\bigl[1+r^2+2r\cos(\phi\pm2\theta)\bigr].
 \label{eq:f}
\end{equation}
Equation~\eqref{eq:total} is invariant under $\theta\to-\theta$ and $\theta\to\theta+\pi$, so it suffices to consider $0\leqslant\theta\leqslant\pi/2$; the results for $\pi/2\leqslant\theta\leqslant\pi$ follow from $\theta\to\pi-\theta$.

\begin{figure}[t]
 \centering
 \includegraphics[width=\columnwidth]{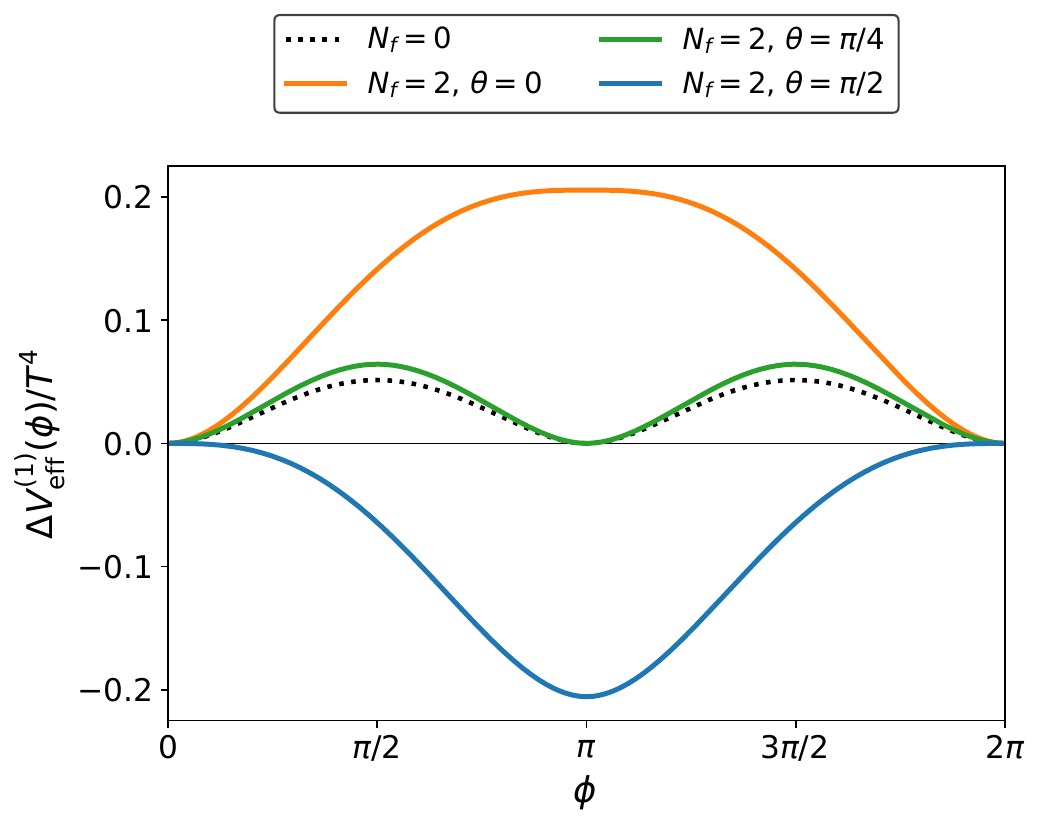}
 \caption{One-loop Polyakov loop potential, Eq.~\eqref{eq:total}, of pure $SU(2)$ Yang-Mills theory (dotted) and two-color QCD (solid, $N_f=2$) with the reflection-twisted boundary condition. The symbol $\Delta$ denotes the difference from the value at $\phi=0$.}
 \label{fig:quark}
\end{figure}

\prlsec{First-order transition to perturbative confinement}
Figure~\ref{fig:quark} shows Eq.~\eqref{eq:total} for $N_f=0$ and $N_f=2$.
The quarks lift the degeneracy of reflection-twisted pure Yang-Mills theory: the deconfined phase is selected at $\theta=0$ and the confined phase at $\theta=\pi/2$.
The quarks select these two phases for the same reason.
Fermions have the lowest free energy when they are antiperiodic in imaginary time.
Removing the uniform background by a gauge transformation turns Eq.~\eqref{eq:twice} into $\psi(\tau+2\beta,\bm x)=-\mathrm e^{-2\mathrm i\theta}P^{-2}\psi(\tau,\bm x)$.
The quarks are thus antiperiodic on the double cover for $P^2=\bm1$ ($\pm P_{\rm d}$) at $\theta=0$ and for $P^2=-\bm1$ ($P_{\rm c}$) at $\theta=\pi/2$.

The global minimum never lies between $\phi=0$ and $\phi=\pi$.
In Eq.~\eqref{eq:total}, the contribution of a quark of momentum $k$ is proportional to $-\ln h$, so it lowers the potential most where $h$ is largest.
Since $h$ in Eq.~\eqref{eq:f} is, for fixed $\theta$ and $r$, a convex quadratic function of $\cos\phi$, it is largest at $\cos\phi=1$ or $\cos\phi=-1$, namely at $\phi=0$ or $\phi=\pi$, and the sign of
\begin{equation}
 h(P_{\rm d})-h(P_{\rm c})=8r(1+r^2)\cos(2\theta)
 \label{eq:fdiff}
\end{equation}
decides which.
Since the gluon term, Eq.~\eqref{eq:cover}, takes its minimum value at both $\phi=0$ and $\phi=\pi$, the quark term alone decides between them, even for $N_f=1$.
The global minimum of Eq.~\eqref{eq:total} is therefore at $\phi=0,2\pi$ ($\pm P_{\rm d}$) for $\cos(2\theta)>0$ and at $\phi=\pi$ ($P_{\rm c}$) for $\cos(2\theta)<0$.
For $\pi/4<\theta<3\pi/4$, fundamental quarks thus realize perturbative confinement~\cite{FS}.

At $\theta=\pi/4$, the confined and deconfined phases remain degenerate.
As $\theta$ increases and exceeds $\pi/4$, $\cos(2\theta)$ changes sign, and the global minimum switches from $\phi=0,2\pi$ to $\phi=\pi$.
Away from the reflection plane, this switch takes the Polyakov loop $P^2$ from $\bm1$ to $-\bm1$: since the one-loop potential is that of the conventional theory at temperature $T'$ with the imaginary quark chemical potential $\mathrm i\theta T$, this switch is the Roberge-Weiss transition~\cite{RW,Kashiwa} between two deconfined phases.
The Roberge-Weiss symmetry of the conventional theory interchanges $P^2=\bm1$ and $P^2=-\bm1$ at $\theta=\pi/4$.
The $\mathbb Z_2$ symmetry on the reflection plane acts differently: it leaves $P^2$ unchanged and exchanges the two deconfining backgrounds $\pm P_{\rm d}$, whereas $P_{\rm c}$ and $-P_{\rm c}$ are gauge equivalent.
On the reflection plane, $\expval{L}$ therefore jumps from $\pm1$ to 0 at leading order: the two vacua related by the $\mathbb Z_2$ symmetry give way to a single symmetric one, and the perturbatively confined phase is realized.

\begin{figure}[t]
 \centering
 \includegraphics[width=\columnwidth]{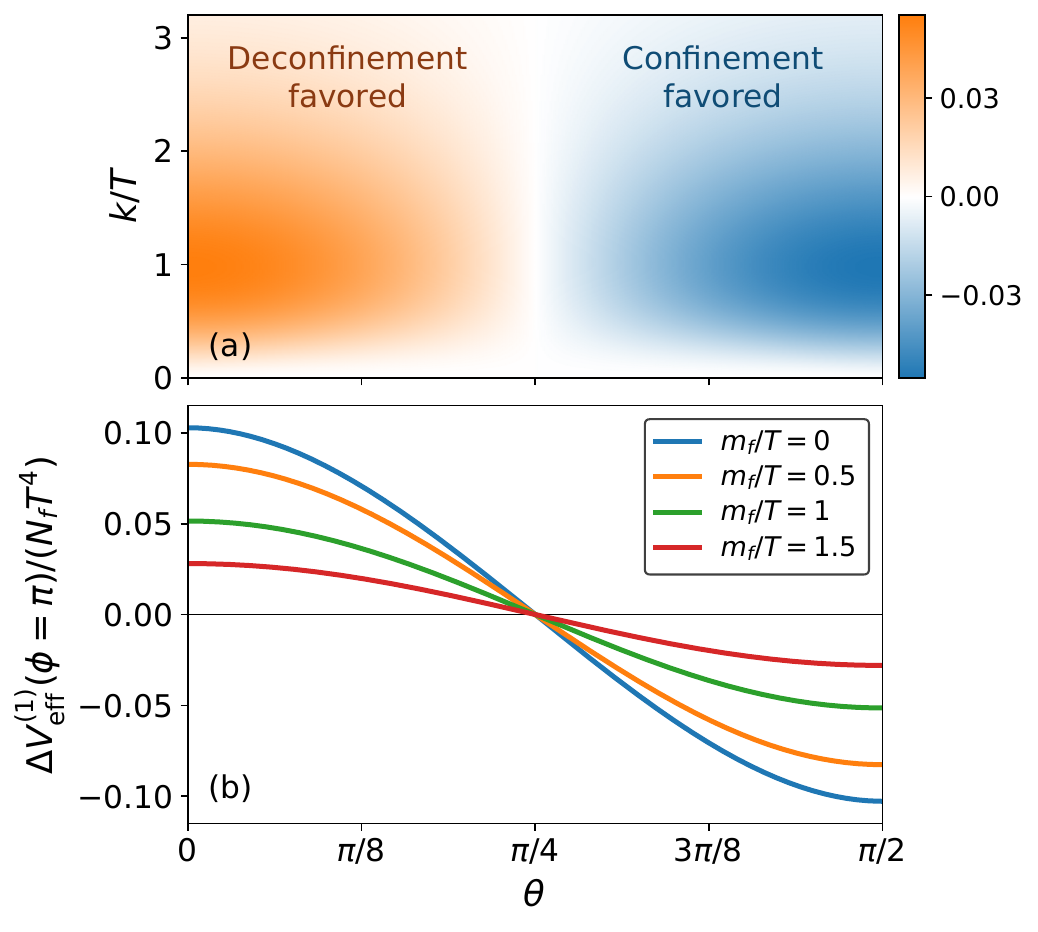}
 \caption{Potential difference between the confining and deconfining backgrounds. (a) Integrand of Eq.~\eqref{eq:diff} for massless quarks as a function of $\theta$ and $k/T$. (b) Value of the integral as a function of $\theta$ for several values of $m_f/T$.}
 \label{fig:cross}
\end{figure}

For $0\leqslant\theta\leqslant\pi/2$, the potential difference between $P_{\rm c}$ and $P_{\rm d}$ is
\begin{align}
 \frac{V_{\rm eff}^{(1)}(P_{\rm c})-V_{\rm eff}^{(1)}(P_{\rm d})}{N_fT^4}
 &=-\frac{1}{2\pi^2}\int_0^\infty\!\!\frac{\dd k}{T}\;\biggl(\frac{k}{T}\biggr)^2\ln\frac{h(P_{\rm c})}{h(P_{\rm d})}\notag\\
 &=\frac{(\pi-4\theta)(\pi^2+4\pi\theta-8\theta^2)}{96\pi}.
 \label{eq:diff}
\end{align}
The integrand of Eq.~\eqref{eq:diff} changes sign at the same point, $\theta=\pi/4$, for all momenta $k>0$, as shown in Fig.~\ref{fig:cross}(a).

For quarks of masses $m_f$, the quark term in Eq.~\eqref{eq:total} becomes a sum over flavors in which $r$ is replaced by $r_f=\mathrm e^{-\sqrt{k^2+m_f^2}/T'}$~\cite{Myers}.
The quark masses and the temperature enter only through $r_f$.
By Eq.~\eqref{eq:fdiff}, $r_f$ changes the magnitude of the integrand but not its sign.
The integral of each flavor therefore still vanishes at $\theta=\pi/4$.
At one loop, the transition point is thus independent of the quark masses, $N_f$, and the temperature.
Figure~\ref{fig:cross}(b) shows the difference as a function of $\theta$ for several quark masses.

The minimum of the Polyakov loop potential is
\begin{equation*}
 \min_\phi V_{\rm eff}^{(1)}=
 \begin{cases}
  V_{\rm eff}^{(1)}(P_{\rm d}) & (0\leqslant\theta<\pi/4),\\
  V_{\rm eff}^{(1)}(P_{\rm c}) & (\pi/4<\theta\leqslant\pi/2).
 \end{cases}
\end{equation*}
Its $\theta$ derivative jumps at $\theta=\pi/4$ by
\begin{align*}
 &\biggl[\pdv{\theta}\min_\phi V_{\rm eff}^{(1)}\biggr]_{\theta=\pi/4-0}^{\theta=\pi/4+0}\\
 &\quad=\pdv{\theta}\bigl[V_{\rm eff}^{(1)}(P_{\rm c})-V_{\rm eff}^{(1)}(P_{\rm d})\bigr]\Big|_{\theta=\pi/4}\\
 &\quad=-8T\sum_f\int\!\!\frac{\dd^3k}{(2\pi)^3}\;\frac{1}{\cosh(2E_f/T)},
\end{align*}
where $E_f=\sqrt{k^2+m_f^2}$.
The right-hand side is negative for any quark masses and equals $-\pi N_fT^4/16$ for massless quarks.
A first derivative of the minimum of the Polyakov loop potential is therefore discontinuous, and the transition is first order.

For fixed finite quark masses and $1\leqslant N_f\leqslant10$, the transition remains first order at sufficiently high temperature.
The $\mathbb Z_2$ symmetry is unbroken in the confined phase and spontaneously broken in the deconfined phase, so the two phases cannot be connected by a crossover.
The barrier between the two minima and the jump of the $\theta$ derivative are of order $g^0$, and higher-order corrections are suppressed by $g^2$.
Two-color QCD with $N_f\leqslant10$ is asymptotically free~\cite{GW,Politzer}, so the corrections decrease as the temperature rises.
For $\pi/4<\theta<3\pi/4$, the confined phase therefore persists at arbitrarily high temperature.

\begin{figure}[t]
 \centering
 \includegraphics[width=\columnwidth]{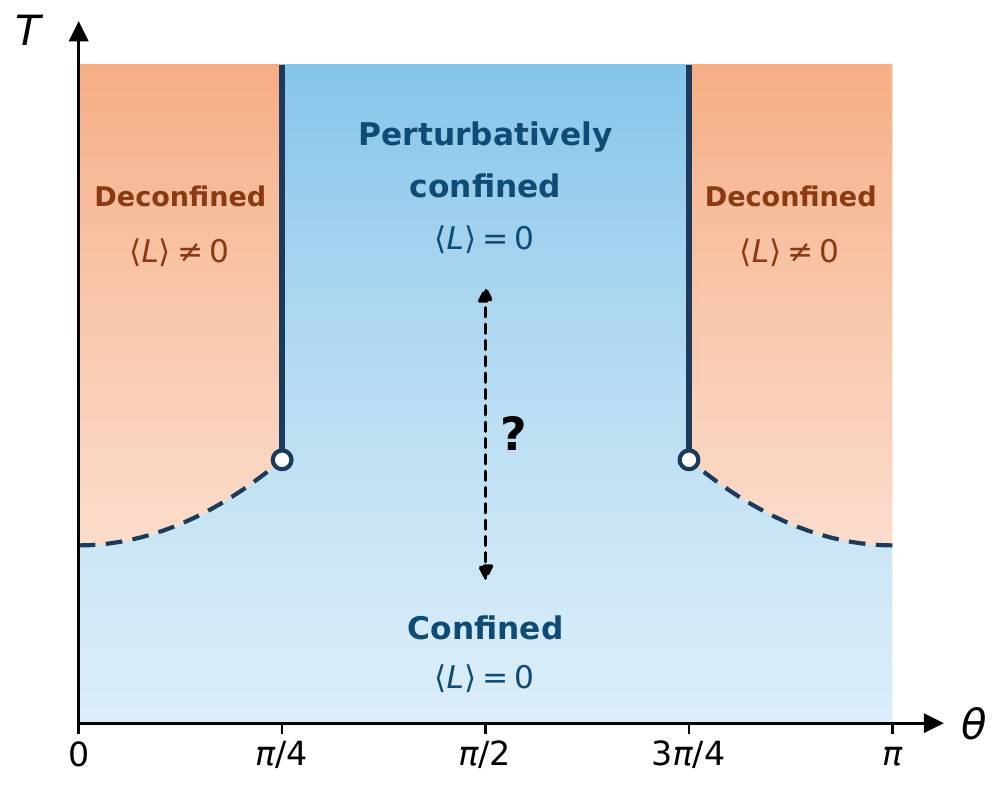}
 \caption{Phase diagram on the reflection plane. Solid lines are the first-order transitions at high temperature. The low-temperature phase, the dashed curves, and the open circles at the lower ends of the solid lines are conjectures. The shading is schematic: darker colors indicate higher temperature. Away from the reflection plane, the bulk is deconfined on both sides of the solid lines.}
 \label{fig:phase}
\end{figure}

Figure~\ref{fig:phase} shows the phase diagram on the reflection plane for $0\leqslant\theta\leqslant\pi$.
The solid lines are the first-order transitions at high temperature.
At low temperature, perturbation theory does not apply, and whether the $\mathbb Z_2$ symmetry is broken is not known.
In Fig.~\ref{fig:phase}, it is assumed to be unbroken.
Under this assumption, a phase transition must separate the high-temperature deconfined phase from the low-temperature phase.
In conventional QCD, by contrast, no symmetry requires one, and physical three-color QCD exhibits a crossover~\cite{Aoki}.
The dashed arrow in Fig.~\ref{fig:phase} indicates that, for $\pi/4<\theta<3\pi/4$, whether a phase transition separates the high- and low-temperature phases is nontrivial.

\prlsec{Conclusion and outlook}
We have studied two-color QCD with a spatial reflection inserted into the partition function.
Although dynamical fundamental quarks break center symmetry explicitly, the fundamental Polyakov loop on the reflection plane remains an exact order parameter of a $\mathbb Z_2$ symmetry.
At one loop, the quarks favor deconfinement at $\theta=0$ and confinement at $\theta=\pi/2$.
In both cases, they select the background that makes them antiperiodic on the double cover.
The two phases are separated by a first-order transition at $\theta=\pi/4$.
As $\theta$ increases and exceeds $\pi/4$, the bulk undergoes the Roberge-Weiss transition between two deconfined phases, whereas the exact $\mathbb Z_2$ symmetry on the reflection plane is restored.

At high temperature, the Roberge-Weiss transition in the bulk and the restoration of the $\mathbb Z_2$ symmetry on the reflection plane occur at the same $\theta$.
The Roberge-Weiss transition of the conventional theory occurs only at high temperature~\cite{RW}, whereas the $\mathbb Z_2$ symmetry on the reflection plane is exact at any temperature.
How far down in temperature the two transitions coincide is therefore an open question (open circles in Fig.~\ref{fig:phase}).
Settling this requires an analysis at temperatures where perturbation theory does not apply.

The $\mathbb Z_2$ symmetry exists for every even number of colors.
For four colors, let $L=\tfrac14\tr P$.
At $\theta=0$, the quarks favor $P^2=\bm1$, which allows both $\abs{L}=0$ and $\abs{L}=1$.
In pure Yang-Mills theory, $\abs{L}=0$ is selected at two loops~\cite{YM}.
At $\theta=\pi/4$, by contrast, the quarks favor $P^2=-\mathrm i\bm1$, and $\det P=1$ forces $\abs{L}=1/2$.
Which of $\abs{L}=0$ and $\abs{L}=1$ is selected at $\theta=0$ in the presence of quarks is not known.
If $\abs{L}=0$ is selected, increasing $\theta$ breaks the symmetry for four colors, the opposite of the two-color case.
Deciding this requires a two-loop calculation with quarks.

\begin{acknowledgments}
The author thanks Kenji Fukushima, Yui Hayashi, and Yuya Tanizaki for fruitful discussions.
\end{acknowledgments}

\bibliography{manuscript_21-25}
\end{document}